\documentclass[11pt,letterpaper]{article}
\usepackage[T1]{fontenc}
\usepackage{lmodern,amsmath,amsthm,amssymb,booktabs,array,geometry}
\usepackage[protrusion=true,expansion=false]{microtype}
\usepackage{tikz}
\usetikzlibrary{arrows.meta}
\usepackage[font=small,labelfont=bf,labelsep=period]{caption}
\usepackage{fancyhdr}
\usepackage[unicode,hidelinks]{hyperref}
\hypersetup{pdftitle={NP-completeness of Tiling Simply Connected Regions with Three Rectangles},pdfauthor={Chao Yang and Jian Shen},pdfkeywords={rectangles, tiling, NP-completeness, row-convex regions}}
\definecolor{ink}{HTML}{183C54}
\definecolor{tint}{HTML}{D9EBF4}
\definecolor{soft}{HTML}{E2F2EF}
\definecolor{pine}{HTML}{096A62}
\definecolor{markred}{HTML}{A43B1D}
\definecolor{wash}{HTML}{F9E5D9}
\renewcommand{\arraystretch}{1.10}
\numberwithin{equation}{section}
\newtheorem{theorem}{Theorem}
\newtheorem{lemma}{Lemma}
\newtheorem{proposition}{Proposition}
\theoremstyle{definition}
\newtheorem{example}{Example}
\newcommand{\R}{\mathcal R}
\newcommand{\Z}{\mathbb Z}
\newcommand{\M}{\mathcal M}
\newcommand{\enc}{\mathcal P}
\newcommand{\bi}[1]{\mathtt{#1}}
\newcommand{\NP}{\mathrm{NP}}
\newcommand{\ind}[1]{\mathbf 1_{\{#1\}}}
\newcommand{\NAND}{\operatorname{NAND}}
\newcommand{\Tstar}{t_*}
\newcommand{\claimhead}[1]{\par\medskip\noindent\textit{#1.}\enspace}
\newcommand{\msc}{\textit{2020 Mathematics Subject Classification.}}
\begin{document}
\begin{center}
{\LARGE\bfseries NP-completeness of Tiling Simply Connected\\[3pt]
Regions with Three Rectangles\par}
\vspace{14pt}
\begin{minipage}[t]{.51\textwidth}
\centering
{\large Chao Yang\par}
\vspace{.4em}
School of Mathematics and Statistics\\
Guangdong University of Foreign Studies\\
Guangzhou 510006, China
\end{minipage}\hfill%
\begin{minipage}[t]{.47\textwidth}
\centering
{\large Jian Shen\par}
\vspace{.4em}
Department of Mathematics\\
Texas State University\\
San Marcos, TX 78666
\end{minipage}
\end{center}
\thispagestyle{plain}

\begin{abstract}
We prove that deciding whether a finite simply connected region of the square lattice can be tiled by translations of the three rectangles $26\times1$, $30\times1$ and $7\times2$ is NP-complete. This proves a conjecture of Igor Pak and Jed Yang. The result holds even when the cells in each nonempty row form an interval. We encode a word by the rectangles crossing a horizontal line. Widening and then contracting each end of a strip allows us to change one entry of the word while preserving the others. The proof determines all possible outputs without prescribing any interior tile.
\end{abstract}

\noindent\msc\ Primary 05B45. Secondary 52C20, 68Q17.

\section{Introduction}\label{sec:intro}
A \emph{region} is a finite union of closed unit squares of the integer lattice with connected interior. We call these squares \emph{cells}. Given a fixed set of rectangles, we ask whether a region specified by its cells is a union of translated copies of the rectangles with pairwise disjoint interiors. In $a\times b$, the width is $a$ and the height is $b$. Rotations are not allowed.

Beauquier, Nivat, R\'emila and Robson~\cite{BNRR} proved that for general regions this problem is NP-complete for a horizontal bar and a vertical bar of lengths at least two if one length is at least three. The hypothesis of simple connectivity makes a difference. R\'emila~\cite{Remila} gave a quadratic-time algorithm for every fixed pair of rectangles on simply connected regions.

Pak and Jed Yang~\cite[Theorem~1.1]{PY} proved NP-completeness for simply connected regions with a fixed set of at most $10^6$ rectangles. Jed Yang~\cite[Theorem~3.3.2]{JY} reduced the number to 117, and Chao Yang and Zhang~\cite[Theorem~4]{YZ} reduced it to 111. Pak and Jed Yang~\cite[Section~7.5]{PY} conjectured that three rectangles suffice. Chao Yang and Zhang~\cite[Conjecture~1]{YZ} restated the conjecture.

A region is \emph{row-convex} if its cells in each nonempty horizontal row form an interval. Put
\[
       A=26\times1,\qquad B=30\times1,\qquad D=7\times2,
       \qquad \R=\{A,B,D\}.
\]
\begin{theorem}\label{thm:main}
Deciding whether a finite simply connected region admits a tiling by translations of rectangles in $\R$ is NP-complete. The problem remains NP-complete for row-convex simply connected regions.
\end{theorem}

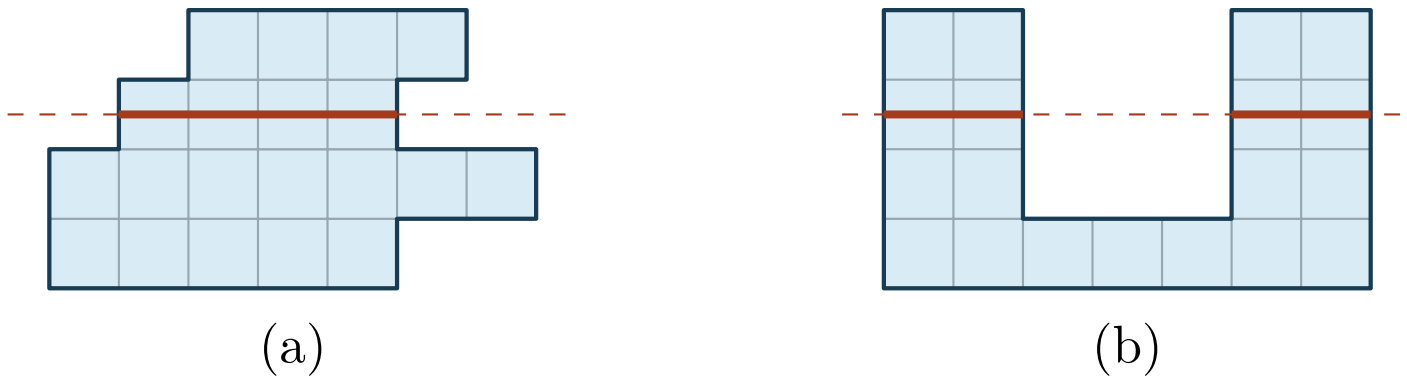
\begin{figure}[htbp]
\centering
\begin{tikzpicture}[x=4.6mm,y=4.6mm,line join=round]
\begin{scope}
\foreach \y/\a/\b in {0/0/5,1/0/7,2/1/5,3/2/6}{
 \fill[tint] (\a,\y) rectangle (\b,\y+1);
 \draw[step=4.6mm,ink!45,thin] (\a,\y) grid (\b,\y+1);
}
\draw[ink,thick](0,0)--(5,0)--(5,1)--(7,1)--(7,2)--(5,2)--(5,3)--(6,3)--(6,4)--(2,4)--(2,3)--(1,3)--(1,2)--(0,2)--cycle;
\draw[markred,dashed](-.6,2.5)--(7.6,2.5);
\draw[markred,line width=1.5pt](1,2.5)--(5,2.5);
\node[below,font=\small] at (3.5,-.2) {(a)};
\end{scope}
\begin{scope}[shift={(12,0)}]
\foreach \a/\b/\c/\d in {0/0/7/1,0/1/2/4,5/1/7/4}{
\fill[tint](\a,\b) rectangle (\c,\d);
\draw[step=4.6mm,ink!45,thin](\a,\b) grid (\c,\d);}
\draw[ink,thick] (0,0)--(7,0)--(7,4)--(5,4)--(5,1)--(2,1)--(2,4)--(0,4)--cycle;
\draw[markred,dashed](-.6,2.5)--(7.6,2.5);
\draw[markred,line width=1.5pt](0,2.5)--(2,2.5) (5,2.5)--(7,2.5);
\node[below,font=\small] at (3.5,-.2) {(b)};
\end{scope}
\end{tikzpicture}
\caption{Both regions are simply connected. Region (a) is row-convex. The marked row of (b) has two components, and the gap opens to the exterior.}\label{fig:U}
\end{figure}

Figure~\ref{fig:U} shows that the second assertion restricts the input to a proper subclass. For one fixed rectangle the leftmost uncovered cell of the lowest unfinished row forces the next tile. Together with R\'emila's algorithm~\cite{Remila}, Theorem~\ref{thm:main} gives the minimum possible number of rectangles for NP-completeness if $\mathrm P\ne\NP$.

\newpage

A polyomino is \emph{orthogonally convex} if the cells in each nonempty row and column form an interval. Chao Yang and Zhujun Zhang~\cite[Theorem~2]{YZpoly} proved that it is undecidable whether seven given orthogonally convex polyominoes tile the plane by translations. In our problem the tiles are fixed and the input is a finite region.

The reductions of Pak and Jed Yang~\cite{PY} and Chao Yang and Zhang~\cite{YZ} use Wang tiles as an intermediate step. We encode a truth assignment directly on a horizontal cut. Our difficulty is to act on a specified part of a long word when every row is a single interval. Once the two endpoints of a row have been chosen, there is no interior boundary at which to impose a test.

Write $|C|$ for the width of a tile $C$. Our choice of rectangles comes from the identities
\begin{align*}
 4|A|&=3|B|+2|D|,\\
 3|A|+6|D|&=4|B|.
\end{align*}
A group of $1+2x$ tall tiles represents the digit $x$. Using the first equality in either direction adds or subtracts one. The second allows us to subtract three. Other fillings of the same widths are possible. We choose the row endpoints to force the desired substitution.

Section~\ref{sec:profiles} describes the encoding and the strips. Section~\ref{sec:local} analyzes one end of a row, and Section~\ref{sec:strip} uses this analysis to determine all outputs of a strip. In Section~\ref{sec:bits} we construct Boolean operations by moving units between adjacent positions. In Section~\ref{sec:reduction} we use these operations to prove NP-hardness by a polynomial-time reduction from 3SAT. The resulting row-convex region is tileable if and only if the formula is satisfiable. We then verify membership in $\NP$ to complete the proof of Theorem~\ref{thm:main}.

\section{Words on horizontal cuts}\label{sec:profiles}
All tile corners have integer coordinates. In fact, take a horizontal line through the interior of a given tile, avoiding all horizontal edges. The component containing the tile has integral endpoints. Since every tile width is an integer, so is the abscissa of the left edge of the tile. A vertical line gives the other coordinate.

\subsection{Profiles}
We record the intervals occupied by the copies of $D$ crossing a horizontal cut between rows. We call this collection the \emph{profile}. A strip is a sequence of consecutive rows, bounded below by its input cut and above by its output cut. A filling of a strip includes the appropriate halves of crossing tiles. Two fillings can be joined if and only if their profiles agree on the common interval. Indeed, equal intervals identify the two halves of each crossing tile. No other tile meets the interiors of both strips.

Fix an odd integer $n\ge7$, and let $N=n-1$. For a word $x=(x_0,\ldots,x_N)$ over $\{0,1,2,3\}$, put
\[
          m_i=1+2x_i,\qquad W(x)=7\sum_{i=0}^{N}m_i
                    =7n+14\sum_{i=0}^N x_i .
\]
From left to right divide an interval of width $W(x)$ into groups indexed by $0,\ldots,N$, giving group $i$ exactly $m_i$ slots of width 7. The profile $\enc(x)$ occupies all slots in the odd groups and none in the even groups. Each group is nonempty. Hence the lengths of the successive free and occupied intervals recover $x$. Since $N$ is even, reflection in a vertical line reverses the word.

\begin{lemma}\label{lem:cap}
There is a row-convex region below a cut which forces $\enc(0^n)$ at the cut. The reflected construction above the cut forces the same profile.
\end{lemma}
\begin{proof}
Use $n+1$ rows with a common left endpoint and successive widths
\[
                  7,\ 14,\ \ldots,\ 7n,\ 7n .
\]
Call each column of width 7 a slot. Number the rows and slots from zero. In row $t<n$ the occupied slots from below are precisely the $i<t$ of parity opposite to $t$. This holds at $t=0$. The free slots are isolated, each has width 7, and only a new $D$ can fill it. This proves the assertion at the next row. On the repeated row $t=n$ the even slots are occupied from below, so the odd slots must be covered by new tiles crossing the cut. Reflect horizontally across the cut for the other end.
\end{proof}

\subsection{Three operations}
Let $p,d$ be integers with $0\le d\le2$ and $2\le p\le p+d\le N-2$. Set $k=p+d$. A strip will choose one position $i$ from $p$ through $k$ and add $q$ to $x_i$, preserving the other digits. Table~\ref{tab:operations} gives the allowed inputs. A deletion must leave the chosen digit nonnegative.
\begin{table}[htbp]
\centering
\caption{Input conditions for a strip. In the last row the three digits are read from left to right.}\label{tab:operations}
\begin{tabular}{@{}ccl@{}}
\toprule
$q$ & $d$ & Condition on the input\\
\midrule
$1$ & $0$ & $x_p\le2$\\
$1$ & $1$ & $x_p=x_{p+1}=0$\\
$-1$ & $0,1$ & None\\
$-3$ & $1$ & None\\
$-3$ & $2$ & $x_p\ne3$ or $(x_{p+1}=0\ \text{and}\ x_{p+2}\ne3)$\\
\bottomrule
\end{tabular}
\end{table}

Here and below $[a,b)$ in a row denotes the cells with left coordinates $a,a+1,\ldots,b-1$. Write $r=N-p$ and set
\begin{equation}\label{eq:times}
\begin{gathered}
 T=\max\{p,r\}+4,\qquad u=T-p,\qquad v=T-r,\\
 F=T+p+2d,\qquad G=T+r,\qquad H=\max\{F,G\}+4.
\end{gathered}
\end{equation}
The strip begins with the interval $[0,W)$, where $W=W(x)$. Starting at row $u$ extend the left end by $a_L$ cells. Starting at row $v$ extend the right end by $a_R$ cells. Contract the left end by $c_L$ cells immediately after row $F$, and the right end by $c_R$ cells immediately after row $G$. Table~\ref{tab:ends} gives the four widths. The last two columns record the total width change and the displacement of the left endpoint.
\begin{table}[!htbp]
\centering\small\renewcommand{\arraystretch}{1.04}
\caption{Changes at the two ends. A positive displacement is to the right.}\label{tab:ends}
\begin{tabular}{@{}crrrrcr@{}}
\toprule
$q$ & $a_L$ & $a_R$ & $c_L$ & $c_R$ & $a_L+a_R-c_L-c_R$ & $c_L-a_L$\\
\midrule
$1$ &52 &52 &30 &60 &$14$ &$-22$\\
$-1$ &30 &60 &52 &52 &$-14$ &$22$\\
$-3$ &26 &52 &60 &60 &$-42$ &$34$\\
\bottomrule
\end{tabular}
\end{table}

Thus row $t$, $0\le t<H$, consists of the single interval
\begin{equation}\label{eq:shape}
 [-a_L\ind{t\ge u}+c_L\ind{t>F},\
    W+a_R\ind{t\ge v}-c_R\ind{t>G}).
\end{equation}
Here $\mathbf 1$ denotes the indicator of the condition in braces. Since $p$ and $r$ have the same parity, $u,v,F,G,H$ are even. There are at least four rows before either widening. The final width is $W+14q$.

Let $\mathbf e_i$ be the word with a single 1 at position $i$ and zeros elsewhere.
\begin{proposition}\label{prop:strip}
For every input in Table~\ref{tab:operations}, the complete set of output profiles of \eqref{eq:shape} with input $\enc(x)$ is
\begin{equation}\label{eq:outputs}
           \{\enc(x+q\mathbf e_i):p\le i\le k,\ x_i+q\ge0\},
\end{equation}
measured from the final left endpoint. In particular, if the set is empty, there is no filling even with a free output cut.
\end{proposition}

\section{The effect of a boundary contraction}\label{sec:local}

\subsection{Free intervals in one row}
Read a tiling from bottom to top. In the current row a copy of $D$ either arrives from below or starts here. Call its contribution to the row a \emph{down tile} or an \emph{up tile}, respectively. Call $A$ and $B$ bars. The down tiles are already fixed. A \emph{gap} is a maximal interval left after removing them. The gap is filled with bars and up tiles. Every up tile must also fit in the next row.

Suppose a gap has width $7m+26a_0+30b_0$. We call a filling a \emph{change} if its numbers of up tiles and bars differ from $m,a_0,b_0$. Rearranging the same pieces is allowed. We first give all the changes we need, without regard to the boundary of the next row.

\begin{lemma}\label{lem:arithmetic}
Let $m\in\{0,1,3,5,7\}$. If the given bars consist of at most two of the same kind, including none, there is no change. For the other bar collections listed in Table~\ref{tab:arith}, the table gives all changes.
\end{lemma}

\begin{table}[!htbp]
\centering\small\renewcommand{\arraystretch}{1.04}
\caption{Changes in a gap. The condition in the last column is for the width equation alone.}\label{tab:arith}
\begin{tabular}{@{}ccrl@{}}
\toprule
Given bars & Resulting bars & Change in up tiles & Condition\\
\midrule
$3A$ & $4B$ & $-6$ & $m\ge6$\\
$3B$ & $4A$ & $-2$ & $m\ge2$\\
$4A$ & $3B$ & $2$ & All $m$\\
$4A$ & $A+4B$ & $-6$ & $m\ge6$\\
$4B$ & $3A$ & $6$ & All $m$\\
$4B$ & $B+4A$ & $-2$ & $m\ge2$\\
$A+B$ & None & $8$ & All $m$\\
\bottomrule
\end{tabular}
\end{table}

\begin{proof}
In a change, let $\alpha,\beta,\gamma$ be the increments in the numbers of $A,B$ and up tiles, respectively. Since the width is unchanged,
\begin{equation}\label{eq:width}
 26\alpha+30\beta+7\gamma=0,\qquad
                 \alpha\equiv\beta\pmod7 .
\end{equation}
The congruence follows since $26\equiv-2$ and $30\equiv2\pmod7$. The gap has width at most $4\cdot30+7\cdot7=169<7\cdot26$. Thus each filling contains at most six bars in total.

If $\alpha\beta\ge0$, then $|\alpha-\beta|\le6$. Hence $\alpha=\beta$, and~\eqref{eq:width} gives $\gamma=-8\alpha$. Since $m\le7$, introducing a pair $A+B$ is impossible. Removing such a pair is possible only in the last row of Table~\ref{tab:arith}, giving eight extra up tiles.

Suppose $\alpha\beta<0$. Cancel bars of the same type present in both fillings. If $h$ bars of one type are replaced by $\ell$ of the other, then
\[
       h+\ell=|\alpha-\beta|\equiv0\pmod7,\qquad
       0<h+\ell\le4+6<14.
\]
Thus $h+\ell=7$. If $h\le2$, the width available after cancellation is at most $2\cdot30+7\cdot7=109$, whereas the new bars alone need at least $5\cdot26=130$. Hence $h=3$ or 4. The only exchanges are given in both directions by
\[
                4\cdot26=3\cdot30+2\cdot7,\qquad
                3\cdot26+6\cdot7=4\cdot30 .
\]
Retaining any unused bar and requiring $m+\gamma\ge0$ gives exactly the first six rows of Table~\ref{tab:arith}.
\end{proof}

\subsection{How a bar can move}
Call a completed row $t$ \emph{regular} if, ignoring the bars, the tall tiles form $n$ consecutive groups in alternating directions, each of size $1,3,5$ or 7. Group $i$ points up just when $i\equiv t\pmod2$. From the input profile the even groups of row 0 are gaps of widths $7m_i$. Lemma~\ref{lem:arithmetic} forces their fillings. In a sequence of equal rows with no bars, the directions reverse at every step and the group sizes are preserved.

\begin{figure}[htbp]
\centering
\begin{tikzpicture}[x=.096cm,y=.68cm,font=\small]
\foreach \l/\r/\tag/\col in {0/7/1/tint,7/33/0/wash,33/40/2/soft,40/47/2/soft,47/54/2/soft,54/61/1/tint,61/87/0/wash,87/94/1/tint,94/101/1/tint,101/108/2/soft,108/115/1/tint,115/122/2/soft,122/129/1/tint}{
\draw[draw=ink,fill=\col](\l,0)rectangle(\r,1);
\ifnum\tag=0 \node at ({(\l+\r)/2},.5){$A$};\fi
\ifnum\tag=1 \node at ({(\l+\r)/2},.5){$\uparrow$};
\draw[ink,fill=tint](\l,1.6)rectangle(\r,2.6);
\node at ({(\l+\r)/2},2.1){$\downarrow$};\fi
\ifnum\tag=2 \node at ({(\l+\r)/2},.5){$\downarrow$};\fi}
\foreach \l/\r/\w in {7/54/47,61/87/26,101/108/7,115/122/7}{
\draw[pine](\l,1.6)rectangle(\r,2.6);
\node at ({(\l+\r)/2},2.1){$\w$};}
\foreach \l/\r/\j in {0/7/0,33/54/1,54/101/2,101/108/3,108/115/4,115/122/5,122/129/6}{
\draw[ink!75](\l+.4,-.15)--(\r-.4,-.15);
\node[below] at ({(\l+\r)/2},-.19){$\j$};}
\node[left] at (0,2.1){$t+1$};
\node[left] at (0,.5){$t$};
\node[below left] at (0,-.19){group};
\node[above] at (30.5,2.63){main gap};
\node[above] at (74,2.63){auxiliary gap};
\end{tikzpicture}
\caption{Arrows indicate the directions of the tall tiles. The first bar and group 1 release a main gap of width $26+3\cdot7=47$. The second bar releases an auxiliary gap within group 2.}\label{fig:gaps}
\end{figure}
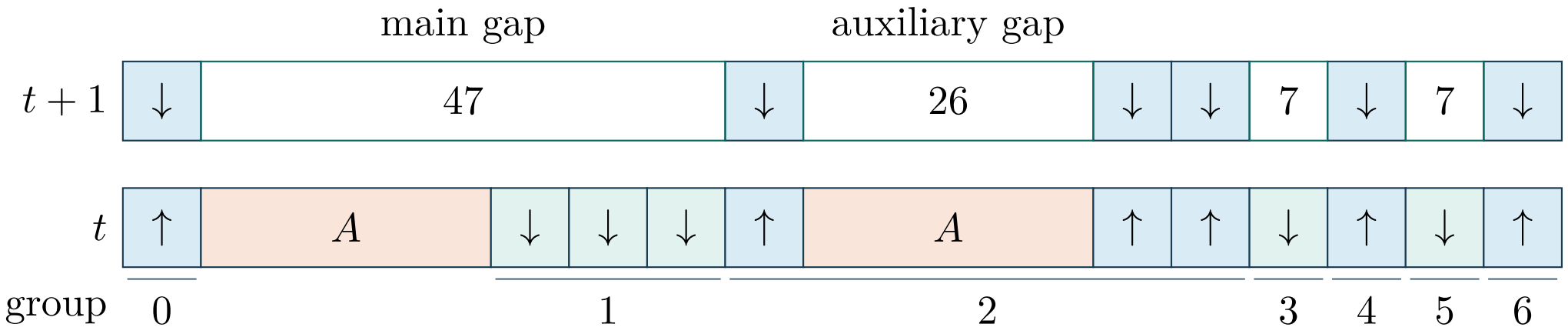

Consider the next row above a regular row, before either contraction. Each old up tile is now a fixed down tile. The free intervals are of two kinds, illustrated in Figure~\ref{fig:gaps}.

\begin{enumerate}
\item A \emph{main gap} at $i$ contains the positions released by the old down group $i$, including all bars in and next to it, up to the nearest fixed tile or the boundary on each side. It cannot contain a second down group since a nonempty up group lies between them. Take $m$ equal to the size of the released group.
\item An \emph{auxiliary gap} at $i$ lies between consecutive members of an old up group $i$, or outside the last such member at an end of the row. It contains only positions released by bars. Here $m=0$.
\end{enumerate}

At a widening, include the added width as one or two bars in the end main gap, according to Table~\ref{tab:ends}. This is possible because both end indices and both widening times are even. So long as no change occurs we may match the bars before and after each filling by any bijection preserving their lengths. In particular every bar can be traced back to the end at which it entered.

A bar placed before the first or after the last up tile of a main gap $i$ enters the adjacent main gap $i-1$ or $i+1$ on the next row, if that neighbor exists. A bar left between up tiles, or outside at the boundary, enters an auxiliary gap at $i$. A bar in an unchanged auxiliary gap returns to the main gap at the same index on the following row.

Thus the index of a bar changes by at most one per row. A bar which increases its index by one in every row always enters main gaps. This argument applies up to the first change. It starts again after any change leaving the groups regular.

\subsection{A one-sided lemma}
The next lemma uses only one up tile and the groups between it and the endpoint. Write
\[
     \M=\{7a+26b+30c:a,b,c\in\Z_{\ge0}\}.
\]
A string of bars means consecutive bars in the physical row.

\begin{lemma}\label{lem:side}
Suppose both widenings have occurred and row $t$ is filled. Put $j=F-t$ and assume $0\le j\le N$. Starting at the left, ignore bars and suppose we see the regular groups $0,\ldots,j-1$ followed by an up tile $P$. We make no assumption on the row to the right of $P$.

Let $S$ be the collection of bars to the left of $P$. Suppose either that $S$ consists of at most two like bars, or that $S$ consists of one $A$ and one $B$ with at least one in the string immediately preceding $P$. If the filling extends through row $F+1$, then some subcollection of $S$, of total width $h$, satisfies
\begin{equation}\label{eq:pay}
                         h\ge c_L,\qquad h-c_L\in\M .
\end{equation}
The analogous assertion holds from the right with $G-t$ exterior groups and contraction $c_R$.
\end{lemma}

\begin{proof}
We use induction on $j$. If $j=0$, only bars precede $P$. Since $P$ extends to row $F+1$, the contraction cannot cut it. The free interval to its left in that row has width $h-c_L$, where $h$ is the width of all the preceding bars. Filling this interval gives~\eqref{eq:pay}.

Let $j>0$. The last complete group, $j-1$, points down, since $F$ is even. In row $t+1$ the position of $P$ is fixed. Consequently no gap to its left can meet the part on its right. Even if the opposite end contracts, it cannot pass $P$ in a tiling. The last gap before $P$ contains all the positions released by group $j-1$.

For at most two like bars, Lemma~\ref{lem:arithmetic} leaves the numbers and types in every gap unchanged. Take $P'$ to be the first new up tile of the last gap. Before $P'$ we have the regular groups $0,\ldots,j-2$ and a subcollection of $S$.

Suppose now that $S$ contains one bar of each kind. At least one is in the last gap. Thus the only possible change occurs there, replacing the two bars by eight extra up tiles. If this happens, there are no remaining bars before $P'$. The increased size of the last group is immaterial since we use only its first up tile. If both bars survive before $P'$, the one coming from the last gap is in the string immediately preceding $P'$. If at most one survives, the first hypothesis applies.

In every case we can apply the induction hypothesis at $P'$. The right-hand assertion follows by reading from the other end, since $N$ and $G$ are even.
\end{proof}

First, if~\eqref{eq:pay} requires every bar of a collection of like bars, the induction retains them all at every step. A bar lost from the exterior interval cannot be replaced.

Second, $4,8,22\notin\M$, since each is below 26 and indivisible by 7. At a contraction of 30, $2A$ leaves 22. At 52, $2B$ leaves 8 and $A+B$ leaves 4. The mixed pair falls short of 60. No smaller subcollection works in these cases.

\section{The possible outputs of a strip}\label{sec:strip}

We prove Proposition~\ref{prop:strip}. The idea is to examine a row from which the two contractions are exactly as many rows away as there are intervening groups. From that row on, a bar needed at an end has no time to make up for a delay. Put $\Tstar=T+d$. By~\eqref{eq:times},
\begin{equation}\label{eq:deadlines}
             F-\Tstar=k,\qquad G-\Tstar=N-k.
\end{equation}
Moreover, $\Tstar\equiv k\pmod2$. Thus group $k$ points up in a regular row $\Tstar$. Table~\ref{tab:notation} summarizes the notation.

\begin{table}[htbp]
\centering
\caption{Notation for a strip. Rows and groups are numbered from zero.}\label{tab:notation}
\begin{tabular}{@{}ll@{}}
\toprule
Symbol & Meaning\\
\midrule
$n,\ N$ & Number of groups and last index $n-1$\\
$x_i,\ m_i$ & Digit and number $1+2x_i$ of slots in group $i$\\
$\enc(x),\ W(x)$ & Profile and width of the initial interval\\
$p,\ k=p+d$ & First and last eligible indices\\
$q$ & Change in one digit\\
$u,\ v$ & First rows with added widths $a_L,a_R$, respectively\\
$T,\ \Tstar$ & First and last possible rows of the required change\\
$F,\ G$ & Last rows before contractions by $c_L,c_R$, respectively\\
$H$ & Number of rows in the strip\\
\bottomrule
\end{tabular}
\end{table}

\subsection{Location of the first change}
Suppose the strip has a filling. When group $k$ points up in row $\Tstar$, consider the bars strictly before its first tile and those strictly after its last tile. These two collections are disjoint. A bar between two members of the group belongs to neither collection. By~\eqref{eq:deadlines}, Lemma~\ref{lem:side} applies at each end whenever its hypothesis on the bars holds.

\claimhead{Claim 1. A change occurs by row $\Tstar$}
Otherwise the available bars are $4A,3B,3A$ for $q=1,-1,-3$, respectively. At least one end has at most two bars. For $q=1$, two $A$'s leave 22 after the left contraction, and their width is less than the right contraction. For $q=-1$, two $B$'s leave 8 at either end. For $q=-3$, two $A$'s are too short at either end. In each case no subcollection satisfies~\eqref{eq:pay}, a contradiction.

\claimhead{Claim 2. The first change occurs in the main gap at $i$ in row $T+i-p$, for some $p\le i\le k$}
Let its row be $t$ and its index be $i$. By Lemma~\ref{lem:arithmetic}, the change needs at least three like bars. Each end supplies at most two. Since the index of a bar changes by at most one in a row,
\[
         t\ge u+i=T-p+i,\qquad t\ge v+N-i=T+p-i.
\]
It follows that $T+|i-p|\le t\le\Tstar$. In particular, both widenings have taken place and neither contraction has occurred.

Write $t=T+s$ and $j=p+s$. Then $0\le s\le d$, $i\le j$, and
\begin{equation}\label{eq:diagonal}
                     j\equiv t\pmod2,\qquad G-t=N-j.
\end{equation}
Suppose $i<j$. Only one gap can change in this row, since there are at most four bars. The main gap at $j$ therefore gives its usual up tiles. To the right of the last of these tiles the regular suffix contains at most one old bar and no new bar. The right-hand version of Lemma~\ref{lem:side} contradicts $c_R\ge52$. This argument counts groups from the right. It also applies if an auxiliary gap at $i$ has produced new tall tiles.

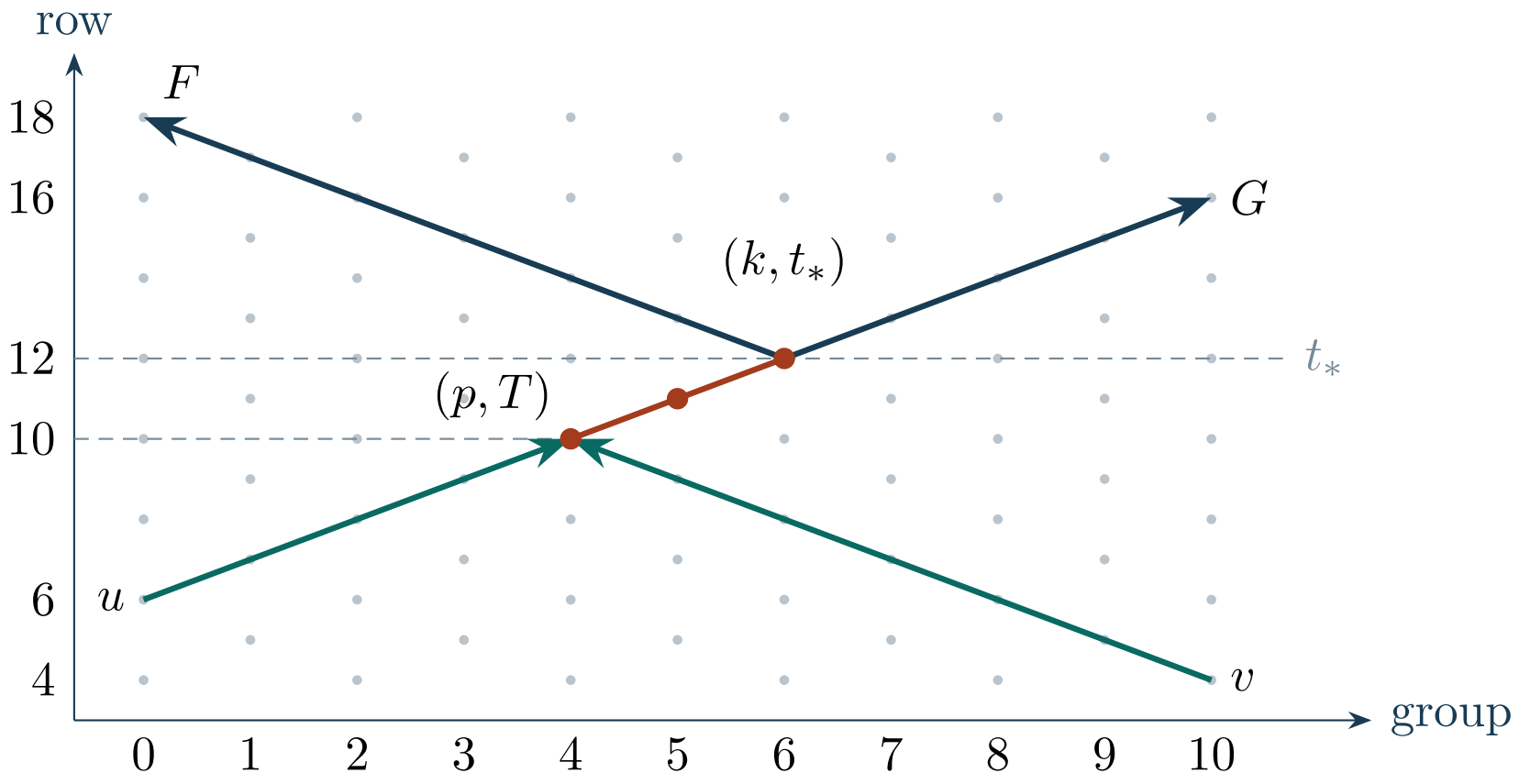
\begin{figure}[htbp]
\centering
\begin{tikzpicture}[x=.77cm,y=.29cm,font=\small,>=Stealth]
\draw[->,ink] (-.65,3)--(-.65,19.6) node[above] {row};
\draw[->,ink] (-.65,3)--(11.5,3) node[right] {group};
\foreach \j in {0,...,10}{
 \node[below]at(\j,3){$\j$};
 \foreach \t in {4,...,18}{
 \pgfmathtruncatemacro{\checkpar}{mod(\j+\t,2)}
 \ifnum\checkpar=0\fill[ink!30] (\j,\t)circle(1pt);\fi}}
\foreach \t in {4,6,10,12,16,18}{\node[left]at(-.65,\t){$\t$};}
\draw[ink!60,densely dashed] (-.65,12)--(10.7,12)node[right]{$t_*$};
\draw[ink!60,densely dashed] (-.65,10)--(4,10);
\draw[pine,very thick,->] (0,6)--(4,10);
\draw[pine,very thick,->] (10,4)--(4,10);
\draw[markred,very thick] (4,10)--(6,12);
\draw[ink,very thick,->] (6,12)--(0,18);
\draw[ink,very thick,->] (6,12)--(10,16);
\foreach \j/\t in {4/10,5/11,6/12}\fill[markred](\j,\t)circle(2.2pt);
\node[above right] at (0,18) {$F$};
\node[right] at (10,16) {$G$};
\node[left] at (0,6) {$u$};
\node[right] at (10,4) {$v$};
\node[above left] at (4,10) {$(p,T)$};
\node[above,fill=white,inner sep=.6pt] at (6,13.7) {$(k,t_*)$};
\end{tikzpicture}
\caption{The case $N=10$, $p=4$ and $d=2$. Dots mark the up groups in regular rows. The lower lines give the earliest arrivals from the two ends. The three enlarged dots are the possible locations of the first change. The upper lines give the distances in~\eqref{eq:deadlines}.}\label{fig:dist}
\end{figure}

Consequently $i=j$. The equality $t=u+i$ forces a bar from the left to increase its index at every step. Hence the gap is a main gap, proving the claim. Figure~\ref{fig:dist} illustrates the two distance calculations.

\claimhead{Claim 3. The first change uses all the bars and changes $x_i$ by $q$}
For $q=1$ we have $m_i\le5$. Neither change removing six up tiles is possible. Thus all four $A$'s become three $B$'s and $m_i$ increases by two. For $q=-1$ the only possibility is to replace $3B$ by $4A$ and decrease $m_i$ by two. This requires $x_i\ge1$. For $q=-3$ we must replace $3A$ by $4B$ and decrease $m_i$ by six, requiring $x_i=3$. In all cases the new group has size 1, 3, 5 or 7. The row is regular, and all bars now come from one gap.

\subsection{Uniqueness of the change}
\claimhead{Claim 4. No second change occurs through row $\Tstar$}
Suppose a second change occurs in row $T+s'$ with $s'\le d$. From the first change every bar has reached an index at most $p+s'$. A change at a smaller index leaves at most one bar in the regular suffix of~\eqref{eq:diagonal}, which is impossible as in Claim 2. Thus a second change must occur in the main gap at $p+s'$. Its digit has not yet been changed.

For $q=1$ a later index exists only for $d=1$. Its digit was zero. The three $B$'s cannot remove two tiles from a group of size one. For $q=-1$ the only possible later row is $\Tstar$.

\claimhead{Case 1. The second change occurs before $\Tstar$}
We must have $q=-3$, $d=2$, with changes at $p$ and $p+1$. Since $x_p=3$, Table~\ref{tab:operations} gives $x_{p+1}=0$ and $x_{p+2}\ne3$. At $p+1$ the only possible change replaces $4B$ by $3A$ and adds six up tiles. At $p+2$ there are at most five tiles. Hence the three $A$'s cannot change there. A change farther left is again excluded by~\eqref{eq:diagonal}. With only three $A$'s on row $\Tstar$, at least one end fails~\eqref{eq:pay}.

\claimhead{Case 2. The second change occurs in row $\Tstar$}
By Lemma~\ref{lem:arithmetic}, the possibilities for the full collection of bars in this row are
\[
\begin{array}{c|c|c|c}
 q&\text{Before the change}&\text{After the change}&c_L=c_R\\ \hline
 -1&4A&3B\ \text{or}\ 4B+A&52\\
 -3&4B&3A\ \text{or}\ 4A+B&60 .
\end{array}
\]
This includes the possibility that just three bars change and the fourth is elsewhere. The group at $k$ still contains an up tile. The alternatives with three bars fail as in Claim 1.

Write a mixed collection as $4Y+X$, with $X$ the exceptional bar. Choose a side without $X$. If this side contains at most two $Y$'s, it fails~\eqref{eq:pay}. Otherwise the opposite side contains at most one $Y$ and at most one $X$. Every $Y$ was just produced at $k$, so any $Y$ on this opposite side is in the string of bars adjoining the extreme up tile of group $k$. Lemma~\ref{lem:side} applies. The mixed pair has width 56, leaving 4 at a contraction of 52 or falling short of 60. Neither single bar suffices. This proves Claim 4. The proof imposes no upper bound on the size of the new group at $k$ in Case 2.

\subsection{After the change}
\claimhead{Claim 5. The output is forced once $i$ is known}
For $q=1,-1,-3$, respectively, the minimum collections needed on the left and right in row $\Tstar$ are
\begin{equation}\label{eq:split}
                  (B,2B),\qquad (2A,2A),\qquad (2B,2B).
\end{equation}
Indeed, a smaller collection on either side violates Lemma~\ref{lem:side}. The two minima exhaust the available bars. In particular, no bar lies between members of group $k$.

The two inductions in Lemma~\ref{lem:side} must now retain every bar on its own side. After $a$ rows, the left bounding tile is the first up tile of group $k-a$ as long as $a\le k$. The right bounding tile is the last up tile of group $k+a$ as long as $a\le N-k$. At $a=0$ these tiles may coincide.

To see that all group sizes persist, pass from one row to the next. Each bounding tile continues as a down tile and separates the exterior gaps from the intervening gaps. The latter contain no bars. By Lemma~\ref{lem:arithmetic} each released group there keeps its size. The same lemma applies on the two exteriors with at most two like bars each. At a contraction all the bars on that side precede the bounding tile when read from that end. Their total width equals the contraction, leaving no free interval there. From then on, that part of the row has no bars and the same argument applies up to the other bounding tile. This proves the assertion by induction also when $F\ne G$.

After both contractions all further rows are forced. Since $H-1$ is odd, the last row sends up exactly the odd groups. This proves the inclusion in~\eqref{eq:outputs} from left to right.

\subsection{Existence of each filling}
Fix an eligible $i$ with $x_i+q\ge0$. At row $u$ put the added left bars at the right end of main gap 0. Move them one index to the right in each row. They reach $i$ in row $t_i=u+i=T+i-p$.

At the right endpoint let the added bars wait $2(i-p)$ rows. To wait two rows, put the bars beyond the last up tile and fill the resulting auxiliary gap with the same bars in the next row. Two rows after the start they are again in the end main gap. After waiting, move them left by one index per row. They reach $i$ in row
\[
                  v+2(i-p)+N-i=T+i-p=t_i .
\]
Until the meeting the two collections use separate gaps. At $i$ make the substitution in Claim 3, putting the two collections in~\eqref{eq:split} at the corresponding ends of the gap.

Move both collections outward at one index per row. The right and left arrival times are, respectively,
\[
          t_i+N-i=G,\qquad t_i+i=T+2i-p=F-2(k-i).
\]
Wait $2(k-i)$ rows at the left end by the reflected procedure. The two contractions remove exactly the returning bars. All other groups can be filled without a change. This gives every required output and completes the proof of Proposition~\ref{prop:strip}.\hfill$\square$

\begin{figure}[htbp]
\centering
\begin{tikzpicture}[x=.045cm,y=.30cm,font=\scriptsize]
\begin{scope}[shift={(0,0)}]
\foreach \x/\y in {59/-1,73/-1,87/-1,52/0,66/0,80/0,94/0,59/1,73/1,87/1,52/2,66/2,80/2,94/2,59/3,73/3,87/3,52/4,66/4,80/4,146/4,59/5,73/5,139/5,0/6,66/6,132/6,146/6,7/7,125/7,139/7,0/8,44/8,51/8,58/8,132/8,146/8,37/9,65/9,139/9,30/10,44/10,51/10,58/10,72/10,146/10,37/11,65/11,79/11,30/12,44/12,51/12,58/12,72/12,86/12,37/13,65/13,79/13,30/14,44/14,51/14,58/14,72/14,86/14,37/15,65/15,79/15}{
\draw[ink,line width=.28pt,fill=tint](\x,\y)rectangle ++(7,2);
}
\foreach \x/\y in {94/4,120/4,87/5,113/5,7/6,33/6,80/6,106/6,14/7,40/7,73/7,99/7}{
\draw[ink,line width=.28pt,fill=wash](\x,\y)rectangle ++(26,1);
\node[inner sep=0pt] at (\x+13,\y+.5){$A$};
}
\foreach \x/\y in {14/8,65/8,95/8,7/9,72/9,102/9,0/10,79/10,109/10,0/11,86/11,116/11,0/12,93/12,123/12}{
\draw[ink,line width=.28pt,fill=soft](\x,\y)rectangle ++(30,1);
\node[inner sep=0pt] at (\x+15,\y+.5){$B$};
}

\draw[ink,thick] (52,0)--(52,6)--(0,6)--(0,13)--(30,13)--(30,16)
 (101,0)--(101,4)--(153,4)--(153,13)--(93,13)--(93,16);
\draw[markred,densely dashed,thick](47,0)--(106,0) (25,16)--(98,16);
\node[below,font=\small] at (76.5,-1.28) {$i=2,\quad x'=\bi{0010000}$};
\end{scope}
\begin{scope}[shift={(181,0)}]
\foreach \x/\y in {59/-1,73/-1,87/-1,52/0,66/0,80/0,94/0,59/1,73/1,87/1,52/2,66/2,80/2,94/2,59/3,73/3,87/3,52/4,66/4,80/4,94/4,59/5,73/5,87/5,0/6,66/6,80/6,146/6,7/7,73/7,139/7,0/8,14/8,132/8,146/8,7/9,51/9,58/9,65/9,139/9,0/10,44/10,72/10,146/10,37/11,51/11,58/11,65/11,79/11,30/12,44/12,72/12,86/12,37/13,51/13,58/13,65/13,79/13,30/14,44/14,72/14,86/14,37/15,51/15,58/15,65/15,79/15}{
\draw[ink,line width=.28pt,fill=tint](\x,\y)rectangle ++(7,2);
}
\foreach \x/\y in {101/4,127/4,101/5,127/5,7/6,33/6,94/6,120/6,14/7,40/7,87/7,113/7,21/8,47/8,80/8,106/8}{
\draw[ink,line width=.28pt,fill=wash](\x,\y)rectangle ++(26,1);
\node[inner sep=0pt] at (\x+13,\y+.5){$A$};
}
\foreach \x/\y in {21/9,72/9,102/9,14/10,79/10,109/10,7/11,86/11,116/11,0/12,93/12,123/12}{
\draw[ink,line width=.28pt,fill=soft](\x,\y)rectangle ++(30,1);
\node[inner sep=0pt] at (\x+15,\y+.5){$B$};
}

\draw[ink,thick] (52,0)--(52,6)--(0,6)--(0,13)--(30,13)--(30,16)
 (101,0)--(101,4)--(153,4)--(153,13)--(93,13)--(93,16);
\draw[markred,densely dashed,thick](47,0)--(106,0) (25,16)--(98,16);
\node[below,font=\small] at (76.5,-1.28) {$i=3,\quad x'=\bi{0001000}$};
\end{scope}
\end{tikzpicture}
\caption{Both choices in a single strip with $n=7$, $p=2$, $d=1$, $q=1$ and input $\bi{0000000}$. Here $x'$ denotes the output word. The dashed segments mark the two cuts. Unlettered rectangles are copies of $D$. The substitution occurs in row 8 on the left and row 9 on the right. The vertical scale is enlarged.}\label{fig:twochoices}
\end{figure}
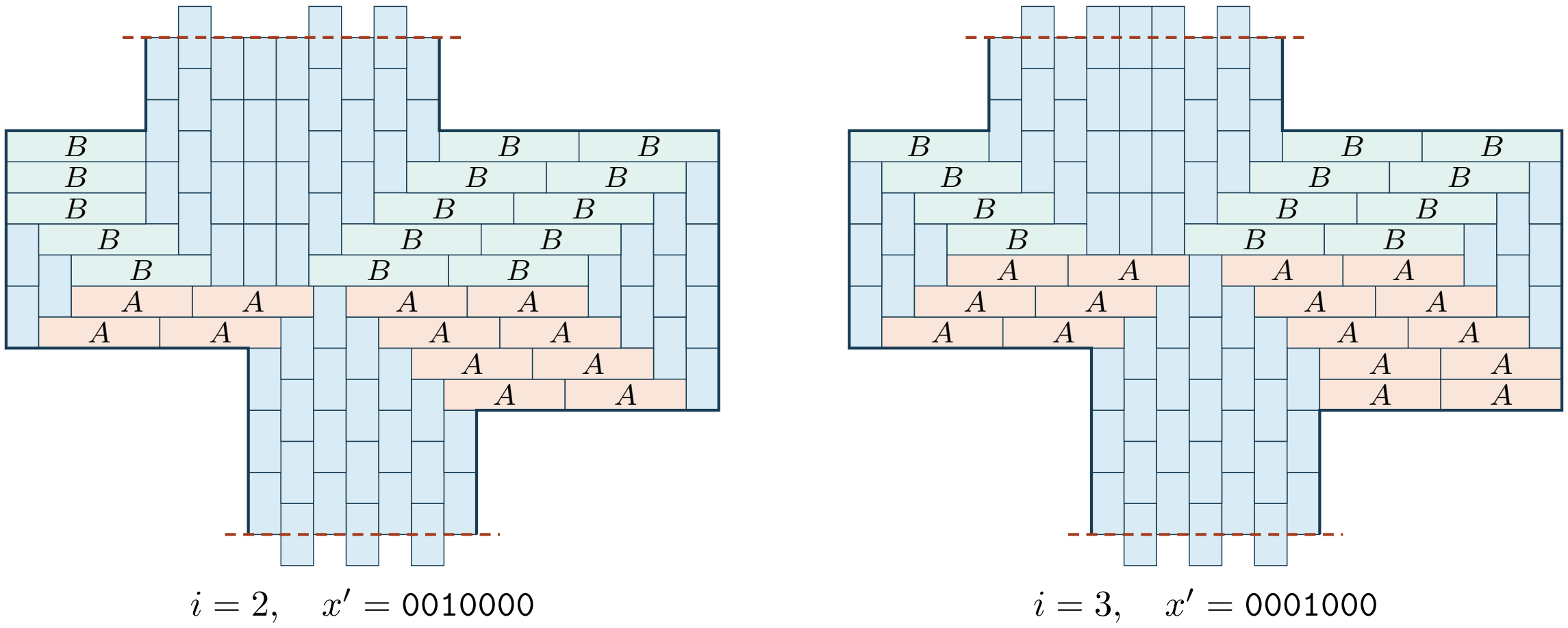

Figure~\ref{fig:twochoices} shows the two possible positions of an addition on a blank pair. In both tilings $u=6$, $v=4$ and $F=G=12$. For $i=2$ the left returning bar waits two rows. For $i=3$ the right incoming bars wait two rows.

\begin{example}\label{ex:guard}
The last condition of Table~\ref{tab:operations} is necessary for this strip. Suppose the three digits are $(3,s,z)$ with $s\ge1$. In the three successive main gaps at $p,p+1,p+2$ make the changes
\[
          3A\longrightarrow4B,\qquad
          4B\longrightarrow B+4A,\qquad
          4A\longrightarrow3B .
\]
Send all four bars right at the first change. At the second send one $B$ left and the four $A$'s right. At the last send one $B$ left and two right. The earlier returning $B$ waits two rows on the left. Both contractions are met and the output digits are $(0,s-1,z+1)$. In particular $\bi{310}$ can give $\bi{001}$. If $z=3$, the last group has nine slots, which may simply be retained. For the remaining excluded input $\bi{303}$, use $3A\to4B\to3A\to4B$, moving all bars right until the last change and then splitting them equally. This gives $\bi{030}$.
\end{example}

\clearpage
\begingroup
\setlength{\abovedisplayskip}{7pt plus 2pt minus 2pt}
\setlength{\belowdisplayskip}{7pt plus 2pt minus 2pt}
\section{Four operations on Boolean values}\label{sec:bits}

A \emph{program} is a sequence of strips joined along their full horizontal cuts. We call a digit 0 a blank. For a bit $x$ let $\bar x=1-x$ and represent $x$ by the pair
\[
                         E(x)=(\bar x,x).
\]
Thus $E(0)=\bi{10}$ and $E(1)=\bi{01}$. Juxtaposition denotes concatenation.

\begin{lemma}\label{lem:programs}
There are programs realizing the following four maps, with the numbers of strips indicated in parentheses.
\begin{align*}
 E(x)&\longmapsto E(\bar x) &&(6),\\
 E(x)0&\longmapsto 0E(x) &&(14),\\
 0E(x)0&\longmapsto E(\bar x)E(\bar x) &&(21),\\
 E(x)E(y)0&\longmapsto 0E(\bar x y)00 &&(43).
\end{align*}
For each input the indicated output exists and is the only possible output. The displayed positions may be anywhere in the word with at least two positions on either side. All other digits remain unchanged.
\end{lemma}

\noindent\textit{Proof.} Think of a digit as a number of units. We can let one unit stay in place or move to a neighbor. By requiring two units to meet, a later deletion can force the desired choice.

\subsection{Two elementary operations}
Number the displayed positions locally from 1. Each of the following operations is a fixed sequence of strips from Proposition~\ref{prop:strip}.

\claimhead{Transfer}
For adjacent positions $i,j$ let $T_{ij}$ add one at $j$ and then subtract one on the pair. If the digits at $i,j$ in that order are $a,b$ with $b\le2$, the possibilities are
\[
       (a,b)\longmapsto (a,b)
          \quad\text{or, if }a>0,\quad (a-1,b+1).
\]
Indeed the subtraction can undo the addition or take a unit from $i$. We say the transfer is used if a unit moves. Either way it costs two strips.

\claimhead{Test}
Let $j-i$ be 1 or 2. Suppose the digits at $i,j$ are at most $r,s$, respectively, with $1\le r,s\le3$. The test $C_{ij}(r,s)$ adds $3-r$ at $i$ and $3-s$ at $j$, one unit at a time, and then subtracts three at one position in $[i,j]$. It costs $7-r-s$ strips. We write $C_{ij}(r)$ when $r=s$.

For $j=i+2$ we require that the middle digit be at most 2. If the first digit equals $r$, we also require that the middle digit be zero and the last digit be less than $s$. This ensures the last condition of Table~\ref{tab:operations} after the additions. We must establish these bounds on every branch, including those that will later fail.

An endpoint can be cleared exactly when its digit was at its bound before the additions. If neither digit was at its bound, the filling stops. In particular, when the endpoint sum is at most $r$, the only successful inputs and outputs at the endpoints of $C_{ij}(r)$ are
\begin{equation}\label{eq:collect}
             (r,0)\longmapsto(0,3-r),\qquad (0,r)\longmapsto(3-r,0).
\end{equation}
Thus the test requires all $r$ units to meet at one endpoint and leaves $3-r$ at the other.

\subsection{Negation, shift and copy}
\claimhead{Negation}
Apply $C_{12}(1)$ to $E(x)$. By~\eqref{eq:collect} the result is $(2x,2\bar x)$. Subtracting one on the pair gives $(x,\bar x)=E(\bar x)$. This costs $5+1=6$ strips.

\claimhead{A common first step}
Put $P(x)=(2x,0,2\bar x)$. Both $E(x)0$ and $0E(x)$ can be changed into $P(x)$ in seven strips. Use $T_{23}$ on the first input and $T_{21}$ on the second, followed in either case by $C_{13}(1)$. There is just one unit. It must reach an endpoint for the test to succeed, so just before a successful test the word is $(\bar x,0,x)$. The test gives $P(x)$. The three-position hypothesis holds even if the unit stays in the middle, since the total is one.

\claimhead{Shift}
From $E(x)0$ form $P(x)$. Apply $T_{12}$ twice and then $C_{23}(2)$. If $x=1$, both units must move from position 1 to position 2. If $x=0$, both are already at position 3. Thus~\eqref{eq:collect} gives $(0,\bar x,x)$ in $7+4+3=14$ strips.

\claimhead{Complemented copy}
Change the first three digits of $0E(x)0$ into $P(x)$. Apply $T_{12}$ and $T_{34}$, followed by $C_{24}(1)$. Only one of the two transfers has a nonempty source. The test forces it to move one unit. Thus the successive words along every successful filling are
\[
 (2x,0,2\bar x,0)
 \longmapsto (x,x,\bar x,\bar x)
 \longmapsto (x,2\bar x,\bar x,2x).
\]
Before the test the middle digit of the tested triple is at most 2. If position 2 contains a unit, it came from position 1, so positions 3 and 4 are both zero. This verifies the three-position hypothesis.

Finally use $T_{23}$ and $C_{34}(2)$. If $x=0$, a second unit must reach position 3. If $x=1$, the two units are already at position 4. We obtain
\[
                     (x,\bar x,x,\bar x)=E(\bar x)E(\bar x).
\]
The cost is $7+(4+5)+(2+3)=21$ strips.

\subsection{The two-input operation}
Set $u=\bar x$ and $v=y$. We shall leave two units in these five positions, both in the first two exactly when $uv=1$. The point is to force them to meet at 2 in this case and at 3 otherwise.

\claimhead{Step 1. Preparing the inputs}
Apply $C_{12}(1)$ to $(u,\bar u)$ and add one at position 1. This gives $(3-2u,2u)$. On the last three positions form $P(v)$ from $E(v)0$. Use $T_{54}$ followed by $C_{34}(2,1)$. In these three positions we have
\[
 (2v,0,2\bar v)\longmapsto(2v,t,2\bar v-t)
              \longmapsto(\bar v,2v,\bar v),
\]
where $0\le t\le\bar v$. If $v=1$, the left digit reaches its bound 2. If $v=0$, the middle digit must reach its bound 1, forcing $t=1$. The prepared word is therefore
\begin{equation}\label{eq:prepared}
                      (3-2u,2u,\bar v,2v,\bar v).
\end{equation}

\claimhead{Step 2. Separating the case $(u,v)=(1,0)$}
Apply $T_{32}$ and $T_{43}$, moving $0\le\lambda\le\bar v$ and $0\le\mu\le v$ units, respectively. Now apply $C_{23}(3,1)$. The tested pair before the additions is
\[
             (2u+\lambda,\ \bar v-\lambda+\mu),\qquad
              2u+\lambda\le3,\quad \bar v-\lambda+\mu\le1 .
\]
Position 3 reaches its bound exactly when $\lambda=0$ and $\mu=v$, always possible. Position 2 reaches its bound exactly when $u=\lambda=1$, possible precisely for $(u,v)=(1,0)$, when $\mu=0$. Clearing one of these positions gives
\begin{align}
     &(3-2u,2u,0,v,\bar v) &&\text{for every input},\label{eq:ordinary}\\
     &(1,0,2,0,1) &&\text{also for }(u,v)=(1,0).\label{eq:exception}
\end{align}
\claimhead{Step 3. Leaving two units}
Apply $T_{23}$ and $T_{43}$, followed by $C_{13}(3,2)$. For~\eqref{eq:ordinary} we first get
\[
                    (3-2u,2u-a,a+b,v-b,\bar v),
                 \qquad 0\le a\le u,\quad 0\le b\le v .
\]
Here $a,b$ are the amounts transferred. Positions 2 and 3 each contain at most two units. If position 1 contains three, then $u=a=0$, so position 2 is empty and $a+b\le1$. This verifies the three-position hypothesis.

If $u=0$, the test clears position 1 and leaves
\[
                        (0,0,1+b,v-b,\bar v).
\]
If $u=1$, position 3 must reach 2. This forces $a=b=1$, possible exactly when $v=1$. The result is $(1,1,0,0,0)$.

For the additional word~\eqref{eq:exception} neither transfer can move a unit. The tested triple is $(1,0,2)$, so the test clears position 3 and leaves $(1,0,0,0,1)$. This supplies precisely the missing case $(u,v)=(1,0)$.

Hence every input has a continuation. If $w_i$ denotes the digit now at position $i$, we have
\begin{equation}\label{eq:twounits}
           \sum_{i=1}^5 w_i=2,\qquad
           w_1=u,\qquad w_2=uv,\qquad w_4+w_5\le1 .
\end{equation}

\claimhead{Step 4. Bringing the two units together}
Allow transfers toward position 3, first from the left by $T_{12},T_{23}$ and then from the right by $T_{54},T_{43}$. Finish with $C_{23}(2)$ on the shaded pair.
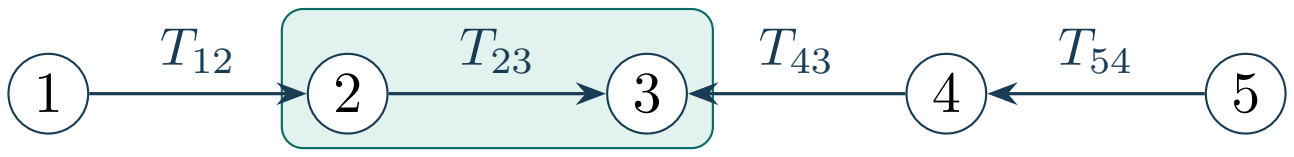
\begin{center}
\begin{tikzpicture}[x=1.98cm,y=1cm,>=Stealth,baseline=(p3.base)]
\draw[pine,fill=soft,rounded corners=4pt] (1.78,-.36) rectangle (3.22,.56);
\foreach \i in {1,...,5}{
\node[draw=ink,circle,fill=white,minimum size=15pt,inner sep=1pt] (p\i) at(\i,0) {$\i$};}
\foreach \i/\j in {1/2,2/3,5/4,4/3} {
\draw[->,ink,semithick] (p\i) --node[above,font=\small] {$T_{\i\j}$} (p\j);}
\end{tikzpicture}
\end{center}
\noindent By~\eqref{eq:collect} the units must meet at 2 or at 3. If $uv=1$, the units start at 1 and 2. They can meet at 2 by using the first transfer alone. They cannot both reach 3, since $T_{23}$ can carry only one unit.

If $uv=0$, at most one unit starts in positions 1 and 2, and no unit can enter this pair from the right. Thus they cannot meet at 2. They can meet at 3, since the first two transfers can bring in the one possible unit from the left and the last two can bring in the one possible unit from the right by~\eqref{eq:twounits}.

The test leaves one unit at the opposite endpoint. The unique output is therefore $0E(uv)00$. The four steps require
\[
           \underbrace{6+7+2+4}_{19}
             +\underbrace{4+3}_{7}
             +\underbrace{4+2}_{6}
             +\underbrace{8+3}_{11}=43\quad\text{strips}.
\]

\noindent For a program of length 45, first add one at the last blank and subtract it there.

The receiving digit never exceeds 2 before a transfer. In the first three maps and Step 1 it is at most 1. In Step 2 it is $2u$ or $\bar v-\lambda$. In Step 3 it starts at zero and receives at most two units, or it stays at 2 in~\eqref{eq:exception}. In Step 4 there are only two units in all.

Each program uses a fixed sequence of strips. For fixed exterior digits all its inputs have the same digit sum, and each strip changes the sum by a fixed amount. Hence all choices use the same row intervals. Proposition~\ref{prop:strip} realizes exactly the choices above and preserves the other digits. Joining the profiles proves Lemma~\ref{lem:programs}.\hfill$\square$

\endgroup
\clearpage

\section{Proof of Theorem~\ref{thm:main}}\label{sec:reduction}

\subsection{An adjacent interchange}
We first show how to use Lemma~\ref{lem:programs} to interchange two neighboring Boolean values in an arbitrarily long list. A list is \emph{packed} if its encoded pairs occupy consecutive positions from the beginning of the working interval, followed by blanks. The locations of the pairs will be specified by the construction.

The shift moves one pair through a blank on its right. To shift a pair at positions $j+1,j+2$ to the left across a blank at $j$, construct the shift starting at $N-j-2$ and reflect the whole program. Indeed, the reverse of $0E(x)$ is $E(1-x)0$. The shift gives $0E(1-x)$, which reverses to $E(x)0$. The two reflections restore the order of the other digits. To insert $s$ available blanks after a specified pair, shift the later pairs $s$ places to the right, beginning with the last pair. To pack the list again, shift the pairs left in order, beginning with the first. No pair crosses another pair in these steps.

\claimhead{Copying}
Open two blanks after $E(x)$. Negate $x$ and shift the resulting pair one place to the right. The four positions now contain $0E(1-x)0$. The third map of Lemma~\ref{lem:programs} gives $E(x)E(x)$.

\claimhead{A two-input operation}
Define $\NAND(x,y)=1-xy$. For two consecutive pairs, open one blank after the second pair and negate the first value. The fourth map gives $0E(xy)00$. Negate this output and pack the list. Thus two adjacent values can be replaced by their NAND.

\claimhead{Interchanging two neighbors}
Let $\oplus$ denote addition modulo 2. Duplicate $x$ and $y$, take the NAND of the middle pair and duplicate the result $r=1-xy$. The successive lists of values are
\[
                (x,y)\longmapsto(x,x,y,y)\longmapsto(x,r,y)
                         \longmapsto(x,r,r,y).
\]
Taking the NAND of each of the two disjoint pairs gives $s=1-xr$ and $t=1-ry$. Since $r^2=r$ and $xyr=0$, one more NAND gives
\[
               1-st=xr+yr-xyr^2=x+y-2xy=x\oplus y.
\]
We can retain the first argument by starting with $(x,x,y)$ and applying this calculation to the last two values. We can retain the second by starting with $(x,y,y)$ and using the first two. Alternating the two procedures gives
\[
 (x,y)\longmapsto(x,x\oplus y)\longmapsto(y,x\oplus y)
             \longmapsto(y,x).
\]
Each step uses only consecutive values. Packing restores every other pair to its original position at the end of the interchange.

\newpage
\subsection{A clause test which preserves the assignment}
We use 3SAT, the problem of deciding whether a Boolean formula in conjunctive normal form with at most three literals per clause is satisfiable. Karp~\cite{Karp} proved that this problem is NP-complete.

Remove tautological clauses and repeated literals. For a two-literal clause $C$, use $(C\vee z)\wedge(C\vee\neg z)$ with a fresh variable $z$. For a single literal use two fresh variables and all four sign choices in four clauses. If the original clause is false, at least one replacement is false for every choice of the new variables. If it is true, all replacements are true. An empty clause gives a fixed negative instance, a single cell. An empty conjunction gives a fixed positive instance, a copy of $A$.

Let the resulting formula have $v_0$ variables and $m_0$ clauses, each on three distinct variables. Start with the lower region of Lemma~\ref{lem:cap}. For each variable, use the addition with $d=1$ on a different blank pair. It gives either $\bi{10}$ or $\bi{01}$ independently. Thus the packed list represents any assignment.

For a clause, move the three variables to the front in literal order by adjacent interchanges. Record these interchanges. Copy each of the three, beginning with the third. Write primes on the copies and leave the unmentioned suffix unchanged. Three more interchanges give
\begin{align*}
 (x,x',y,y',z,z')&\longmapsto(x,y,x',y',z,z')\\
                 &\longmapsto(x,y,x',z,y',z')\\
                 &\longmapsto(x,y,z,x',y',z').
\end{align*}
Negate precisely the copies whose literals are negative. Apply
\[
                     a\vee b=\NAND(1-a,1-b)
\]
twice to the three copies. They are replaced by the encoded truth value $E(w)$ of the clause. Subtract one at the \emph{second position alone} of $E(w)$. By Proposition~\ref{prop:strip} this is possible exactly when $w=1$, and then it leaves two blanks. Pack the remaining list and undo the recorded interchanges in reverse order.

It follows by induction on $j$ that after the first $j$ tests, the possible packed profiles are exactly those representing assignments satisfying the first $j$ clauses. The initial choices give the assertion for $j=0$. Each test keeps precisely the assignments satisfying its own clause and returns those assignments unchanged.

After the last test, subtract one on each encoded pair, erasing its unique 1. The resulting profile $\enc(0^n)$ matches the upper region of Lemma~\ref{lem:cap}. A satisfying assignment gives a filling at every step by the existence part of Proposition~\ref{prop:strip}. Conversely, in any tiling the profiles at successive cuts obey the same induction. Thus the assignment read after initialization satisfies all clauses.

\newpage
\subsection{Uniformity and size of the region}
We verify that the construction is a polynomial-time reduction with the required geometry.

\claimhead{Working space}
Use $2(v_0+6)+1$ working positions and twelve extra blank positions on each side. Thus $n=2v_0+37$ is odd. There are at most three clause copies. An interchange can require one additional copy to retain an argument, and the computation of $\oplus$ uses at most four values in place of two. Thus at most $v_0+6$ pairs are present. Copying uses the two places of the new pair. One further blank suffices for the two-input map. Every operation leaves at least two positions at each end of the full word.

\claimhead{The region depends only on the formula}
All shifts and interchanges are specified by positions. The change in digit sum at every instruction is fixed. Draw each next strip on the preceding output interval, using~\eqref{eq:shape} or its reflection. The same rule draws all rows even after a test with no surviving assignment. Indeed, every program has the prescribed initial sum and a legal computation for that sum. A clause test budgets the deletion of one digit from a pair of sum one. It follows that each formal input width lies between $7n$ and $49n$. Temporary widenings add at most 104 cells. Translate the upper region to the final interval.

\claimhead{Simple connectivity}
Both widenings precede either contraction. By Table~\ref{tab:ends}, every row of an unreflected strip contains the initial interval with at most 34 cells removed at the left and 8 at the right. For a reflected strip interchange these two bounds. At a join the intervals agree, and consecutive rows of a staircase are nested. In particular, successive rows overlap along a segment of positive length.

The interior is therefore connected. Each new closed row rectangle meets the union of the preceding rows in a single segment. The straight-line homotopy from the identity to nearest-point projection onto this segment fixes the segment. It retracts the enlarged union onto the previous one. Induction gives contractibility. Every row is an interval.

\claimhead{Running time}
Moving three variables to the front and back takes $O(v_0+1)$ interchanges per clause. Each interchange uses a constant number of operations on pairs, each costing $O(v_0+1)$ strips including the shifts for packing. Thus there are $O((m_0+1)(v_0+1)^2)$ strips. Each has $O(n)$ rows of width $O(n)$. The region has
\[
                        O\bigl((m_0+1)(v_0+1)^4\bigr)
\]
cells, with polynomially bounded coordinates since the endpoint displacement in each strip is bounded. Its cell list can be written in polynomial time.

Finally a certificate gives the type and integral lower left corner of each tile. Marking the cells checks containment, disjointness and coverage in polynomial time. The region restrictions can also be checked in polynomial time. After testing edge connectivity, a region with $M$ cells has bounding box of side lengths at most $M$. A search from outside the box detects holes, and the occupied cells in each row can be checked directly. This proves membership in $\NP$ and completes the proof of Theorem~\ref{thm:main}.\hfill$\square$

\clearpage
\section*{AI-Use Statement}
The authors designed the overall reduction strategy and developed the constructions and proofs. ChatGPT was used to suggest simplifications for certain proof strategies, polish some statements, and draft the manuscript. The authors are completely responsible for the content of the paper.

\end{document}